\documentclass[a4paper,11pt]{article}
\pdfoutput=1
\usepackage{float}
\usepackage{jheppub}
\usepackage{amsmath,amsfonts,amssymb,amsthm,graphicx,color}
\usepackage{mathrsfs}
\usepackage[dvipsnames]{xcolor}
\usepackage{verbatim}
\usepackage{epsfig}
\usepackage{multirow}
\usepackage{comment}
\usepackage{datetime}
\usepackage{slashed}
\usepackage{framed}
\usepackage{longtable}
\usepackage[mathscr]{euscript}
\usepackage{cancel}
\usepackage{tensor}
\usepackage{mathtools}
\usepackage{caption}
\usepackage{subcaption}
\usepackage[multiple]{footmisc}
\usepackage{pgfplots}
\usepackage[T1]{fontenc}
\usepackage[utf8]{inputenc}
\usepackage{tikz}
\usepackage{placeins}
\usepackage{hyperref}
\usetikzlibrary{decorations.markings}
\usepackage{multirow}
\usepackage{graphicx}

\newcommand{\ft}[2]{{\textstyle\frac{#1}{#2}}}
\newcommand{\nn}{\nonumber}

\def\be{\begin{equation}}
	\def\ee{\end{equation}}
\def\bea{\begin{align}}
	\def\eea{\end{align}}
\def\beaq{\begin{eqnarray}}
	\def\eeaq{\end{eqnarray}}

\title{Kerr waveforms and energy flux at strong coupling}
\author[a]{A.~Cipriani,}
\author[b]{Francesco Fucito,}
\author[b]{Jose F.~Morales,}
\author[c]{A.~Nagar,}
\author[d]{H.~Poghosyan,}
\author[d]{R.~Poghossian}
\affiliation[a]{Friedrich-Schiller Universit\"at Jena, Theoretisch-Physik{\"a}lisches Institut, 07743 Jena, Germany}
\vspace{5mm}
\affiliation[b]{Dipartimento di Fisica, Universit\`a di Roma ``Tor Vergata" \& Sezione INFN  ``Roma Tor Vergata", Via della Ricerca Scientifica 1, 00133, Roma, Italy}
\vspace{5mm}
\affiliation[c]{INFN Sezione di Torino, Via Pietro Giuria 1, 10125 Torino, Italy}
\vspace{5mm}
\affiliation[d]{Yerevan Institute of Physics, Alikhanian Br.2, 0036 Yerevan, Armenia}
\abstract{
We compute the gravitational waveform and energy flux emitted at infinity by a particle moving along circular trajectories around a Kerr black-hole at the leading order of the probe limit by means of a novel resummed version of the PM expansion. Our results are in impressive agreement with numerical solutions, with relative differences of order
  $10^{-13}$  even for frequencies near the last stable circular orbit where the standard PN expansions break down.
}

\usepackage{color}

\begin{document}
	\maketitle
	\flushbottom

\section{Introduction}

Black hole perturbation theory and the Post-Newtonian (PN) expansion were proven to be very useful methods to study gravitational waves (GW).
The gravitational waveform and the energy flux radiated towards the infinity or the horizon by a binary system is computed, in black hole perturbation theory, in terms of the solutions of a confluent Heun differential equation (CHE) with incoming boundary conditions.

 Exact solutions of the CHE are not known, but  perturbative methods have been developed  some time ago \cite{Teukolsky:1973ha,Poisson:1993vp,Tagoshi:1993dm,Poisson:1994yf,Shibata:1994jx,Tagoshi:1994sm,Tanaka:1996lfd,Mino:1997bx,Suzuki:1998vy} to get insights of the solutions which finally crystallized in the so called MST method after the authors of \cite{Mano:1996vt}. This method was also pushed forward to very high PN orders in \cite{Fujita:2010xj,Fujita:2011zk}. Still, the perturbative series coming out of this analysis show  poor convergence, stimulating the authors of \cite{Damour:2007xr,Damour:2008gu} to refine these results introducing a partial factorization of the logarithmic tails hindering the convergence of the PN series. A recent improvement of these results comes from \cite{Ivanov:2025ozg}, where the authors managed to resum all the universal logs up to 4PN.

Recently, new methods to cope with the CHE have been put forward  \cite{Aminov:2020yma,Bianchi:2021xpr,Bianchi:2021mft,Bianchi:2022wku, Bonelli:2021uvf,Bonelli:2022ten,Consoli:2022eey,Fucito:2023afe,Bianchi:2023sfs,Aminov:2023jve, Bautista:2023sdf, Cipriani:2024ygw,Arnaudo:2024rhv,Cipriani:2025ikx}  exploiting the relation between gravity and quantum Seiberg-Witten geometries governing the low energy dynamics of supersymmetric gauge theories. They provide an exact connection formula for confluent Heun solutions and are an extremely flexible and powerful tool to describe  both closed and open orbits  \cite{Ivanov:2025ozg,Cipriani:2026myb}, D-branes and more exotic backgrounds \cite{DiRusso:2024hmd,Bianchi:2024rod,Bianchi:2024vmi}.

In \cite{Cipriani:2026xmx},  these quantum field theory techniques were exploited to derive a complete factorization of tails and tail of tail contributions to the gravitational waveform  showing a significant improvement of the convergence properties of the PN series for the case of the Schwarzschild geometry along the circular trajectory.   In this paper, we  deal with the rotating case. The first problem one finds in extending these results to the Kerr geometry is that for high angular momentum the  last stable circular orbit (LSO) is reached for values of the  velocity $v$ of the probe much larger than those in the case of the Schwarzschild geometry.  At such values of $v$, the quantum Seiberg Witten period $a$ (that in the gravity literature is dubbed as the renormalized angular momentum), which is the monodromy of the solution of the CHE and appears ubiquitously in the ansatz of the solution, becomes almost an integer, leading to a breaking down of the PN series.

In this Letter, we introduce a refined version of the PM expansion  in  \cite{Cipriani:2025ikx} that keeps $\omega M $ exact. We start by describing the construction for a general CHE and then specialize to the case of the angular and radial Teukolsky equations for the Kerr background.

\section{The confluent Heun solution}

The general CHE can be written in the Schr\"odinger like form
\begin{equation}
\Psi''(y)+Q(y)\Psi(y)=0, \label{schro}
\end{equation}
where
\begin{equation}
\begin{aligned}
Q(y)={}&-\frac14+\frac{m_3}{y}
+\frac{1-(m_1-m_2)^2}{4y^2}
+\frac{1-(m_1+m_2)^2}{4(y-x)^2}
\\
&+\frac{
\frac12(m_1^2+m_2^2)-u-\frac14
+\frac{x}{2}(1-m_1-m_2)
}{y(y-x)}.
\end{aligned}
\end{equation}
We look for two independent solutions of \eqref{schro} according to the ansatz
\be
\Psi_\alpha(y)=e^{-y/2}y^{m_3}
\left(1-\frac{x}{y}\right)^{\frac{1-m_1-m_2}{2}} \left[ P(y)H_\alpha(y)
+\widehat P(y)\,y H_\alpha'(y) \right] \label{ansatz}
\ee
with $\alpha = \pm$,
\be
H_\alpha(y)=
y^{\frac12-m_3-\alpha a}
{}_1F_1\!\left(
\frac12-m_3-\alpha a;\,1-2\alpha a;\,y
\right),
\ee
and
\begin{equation}
P(y)=1+\sum_{k=1}^{N_{top}} p_k y^{-k},
\qquad\qquad
\widehat P(y)=\sum_{k=1}^{N_{top}}\widehat p_k y^{-k}.
\label{poly}\end{equation}
Here, differently from the PM expansions in \cite{Cipriani:2025ikx}, $p_k$ and $\hat{p}_k$ are arbitrary functions of $x$.  We will refer to this ansatz as PM$_{x\text{-exact}}$.
Plugging (\ref{ansatz}) into the differential equation (\ref{schro}), using the hypergeometric equation to rewrite $H''$ or higher derivatives in terms of $H$ and $H'$,   and setting to zero the coefficients of $H$ and $H'$, one finds
a system of algebraic equations that can be written in matrix form
 \begin{equation}\label{eq:recurrence}
A_kv_{k+1}+B_kv_k+C_kv_{k-1}=0,\qquad k\geq0,
\end{equation}
with
\begin{equation}\label{eq:vectors}
v_k=\binom{p_k}{\hat p_k},\qquad v_0=\binom10,\qquad v_{-1}= \binom00  ,
\end{equation}
\begin{align}
A_k&= {\rm diag} \left\{ k+1,-k \right\} , \\
B_k&=(k^2-u+a^2)\mathbb I-2k\mathbb{J}
-x\,  {\rm diag} \left\{  k, m_1+m_2-k\right\},
\\
C_k&=2 x w_k \mathbb{J}-x\left[ w_k^2+a^2-\ft{(m_1-m_2)^2}{4}\right]\mathbb I.
\end{align}
and
\be
 w_k=k{-}\frac{1{+}m_1{+}m_2}{2},
\qquad
\mathbb{J}=
\begin{pmatrix}
m_3{-}\ft12\, \, &a^2{-}(m_3{-}\ft12)^2\\
1&\frac12{-}m_3
\end{pmatrix}, \qquad  \mathbb{I}=
\begin{pmatrix}
1&0\\
0&1
\end{pmatrix}.
 \ee
The recurrence (\ref{eq:recurrence}), for $k\geq 1$, determines all the coefficients $p_k$, $\hat{p}_k$ in terms of $p_1$ and $\hat{p}_1$, while setting $k=0$ leads to
\be
p_1=u-a^2 \label{p1ua2}.
\ee
 The coefficient $\hat{p}_1$ is instead undetermined. To fix this, one chooses a large number $N_{\rm tail}$ and sets
 \be
 v_{ N_{\rm tail}  +1 }=0
\label{tail} \ee
 and solves backwards by taking
 \be
 v_k=-F_kv_{k-1}.
 \ee
$F_k$ is a matrix defined recursively as
 \begin{equation}
F_k=(B_k-A_kF_{k+1})^{-1} C_k,
\qquad k=N_{tail}-1,\ldots,1.
\end{equation}
 starting from
\begin{equation}
F_ {N_{\rm tail}}=B_{N_{\rm tail}}^{-1} C_{N_{\rm tail}}.
\end{equation}
 Proceeding in this way one finds the missing coefficients
\begin{equation}
v_1=-F_1v_0.
\end{equation}
In particular, combining this with (\ref{p1ua2}) one finds a compatibility condition
\begin{equation}
u-a^2+(F_1)_{11}=0 \label{compcond}
\end{equation}
 that can be solved for the auxiliary parameter $a$.

 \section{The angular Teukolsky equation}

  The angular part of the Teukolsky equation in Kerr geometry ($\chi=\cos\theta$)
\begin{equation}
\frac{d}{d\chi}
\left[(1-\chi^2)\frac{dS_{\ell m}^{(s)}}{d\chi}\right]
+\left[
A+s+a_J^2\omega^2\chi^2-2sa_J\omega\chi
-\frac{(m+s\chi)^2}{1-\chi^2}
\right]S_{\ell m}^{(s)}=0.
\end{equation}
can be written in the confluent Heun form (\ref{schro}) after the identifications
\begin{equation}
S_{\ell m}^{(s)}(\chi)=
\frac{\Psi( \mathsf{y})}
{\sqrt{ \mathsf{y}( \mathsf{y}-\mathsf{x} )}}, \qquad  \mathsf{x} =4a_J\omega,
\qquad
\mathsf{y}=2a_J\omega (1+\chi),
\end{equation}
 and
\begin{gather}
\mathsf{m}_1=m,\qquad
\mathsf{m}_2=\mathsf{m}_3=s,\qquad
\mathsf{u}=A+\left(s+\ft12\right)^2
-\ft{m+2s-1}{2}\mathsf{x}
+\ft{\mathsf{x}^2}{16}.
\end{gather}
   Periodicity and regularity require
   \begin{equation}
\mathsf{a}=\ell+\frac12,
\end{equation}
On the other hand the separation constant $A$ is determined by solving the compatibility condition (\ref{compcond})
\be
 \mathsf{u} - (\ell+\ft12)^2+(F^{\rm ang}_1)_{11}=0
\ee

  \section{The radial Teukolsky equation}

The radial  Teukolsky equation reads
\begin{equation} \label{eq:teuk_rad}
\Delta^{-s}\frac{d}{dr}
\left(\Delta^{s+1}\frac{dR_{\ell m} }{dr}\right)
+\left[
\frac{K^2-2is(r-M)K}{\Delta}
+4is\omega r-\lambda
\right]R_{\ell m}=T_{\ell m}
\end{equation}
with
\be
\Delta=(r-r_+)(r-r_-),
\qquad
K=(r^2+a_J^2)\omega-a_Jm,
\qquad
\lambda=A+a_J^2\omega^2-2a_Jm\omega.
\ee
Its homogeneous version can be written in the confluent Heun form (\ref{schro}) after the identifications
\begin{equation} \label{eq:first_dict_r}
R_{\ell m}= y^{-s-1}\left(1-\frac{x}{y}\right)^{-\frac{s+1}{2}}\,\Psi  , \qquad x=2i\omega(r_+-r_-)=2i\varepsilon\delta,
\qquad
y=2i\omega(r-r_-)
 \end{equation}
and
\begin{equation}
m_1 =i\ft{\varepsilon-mq}{\delta},\qquad
m_2=s+i\varepsilon,\qquad
m_3=s-i\varepsilon,\quad
u=\left(s{+}\ft12\right)^2
{+}\lambda-\varepsilon^2
{+}i\varepsilon\delta(1{-}2s),
\end{equation}
where
\begin{equation}
q =\frac{a_J}{M},
\qquad
\delta=\sqrt{1-q^2},
\qquad
\varepsilon=2M\omega,
\qquad
 r_\pm=M(1\pm\delta),
\end{equation}
The fundamental solutions of \eqref{eq:teuk_rad}, thanks to the first relation of \eqref{eq:first_dict_r}, are
\be
R_\alpha(y)
=e^{-y/2}y^{-1-s+m_3}
\left(1-\ft{x}{y}\right)^{-\frac{s+m_1+m_2}{2}}
 \left[ P(y)H_\alpha(y)
+\widehat P(y)\,y H_\alpha'(y) \right] . \label{ralpha}
\ee
 Incoming and outgoing solutions can be written as linear combinations of these fundamental solutions
 \begin{equation}
\mathfrak R_{\rm in}
=C_{\rm in}(R_-+t_{\rm in}R_+),
\qquad
\mathfrak R_{\rm up}
=C_{\rm up}(R_++t_{\rm up}R_-).
\label{rin}
\end{equation}
  with some coefficients $t_{\rm in}$, $t_{\rm up}$ and normalizations $C_{\rm in}$, $C_{\rm up}$. The coefficient $t_{\rm up}$ is obtained by expanding the hypergeometrics in (\ref{ralpha}) at $y\to
  \infty$  and requiring that the incoming component in $\mathfrak{R}_{\rm up}$ vanishes. The coefficient $t_{\rm in}$ is obtained by requiring $\mathfrak{R}_{\rm in} \sim H_{\rm in}$, with
   $H_{\rm in}(y)$ a local solution obtained by solving the CHE near the horizon.  More precisely, we write  $H_{\rm in}(y)$  as the   Frobenius series
 \begin{equation}
H_{\rm in}(y)=
e^{(x-y)/2}
\left(\ft yx\right)^{\frac{m_2-m_1-s}{2}}
\left(\ft{y-x}{x}\right)^{-\frac{s+m_1+m_2}{2}}
\sum_{n=0}^{N_{\rm in} } c_n\left(\ft{y-x}{x}\right)^n, \qquad  c_0=1,
\label{nin}
\end{equation}
with coefficients determined by the recurrence
\be
c_{n+1}= \frac{
\left[n(n+1-2m_1-x)+(m_1-\ft12)^2-u\right]c_n
+x(m_1+m_3-n)c_{n-1}
}{
(n+1)(m_1+m_2-n-1)} .
\ee
Finally, $C_{\rm in}$, $C_{\rm up}$ are chosen such as
 \begin{equation}\label{eq:asymptoticsW}
	\frac{\mathfrak{R}_\text{up}}{W} \underset{r\to\infty}{\sim} \frac{e^{i\omega r_\ast}}{r^{2s+1}}
	\,,
	\qquad
	\frac{\mathfrak{R}_\text{in}}{W} \underset{r\to r_+}{\sim} \Delta(r)^{-s}\,\frac{e^{- i\omega r_\ast}}{r_+}\,,
\end{equation}

\begin{figure}
\centering
\includegraphics[width=1\textwidth]{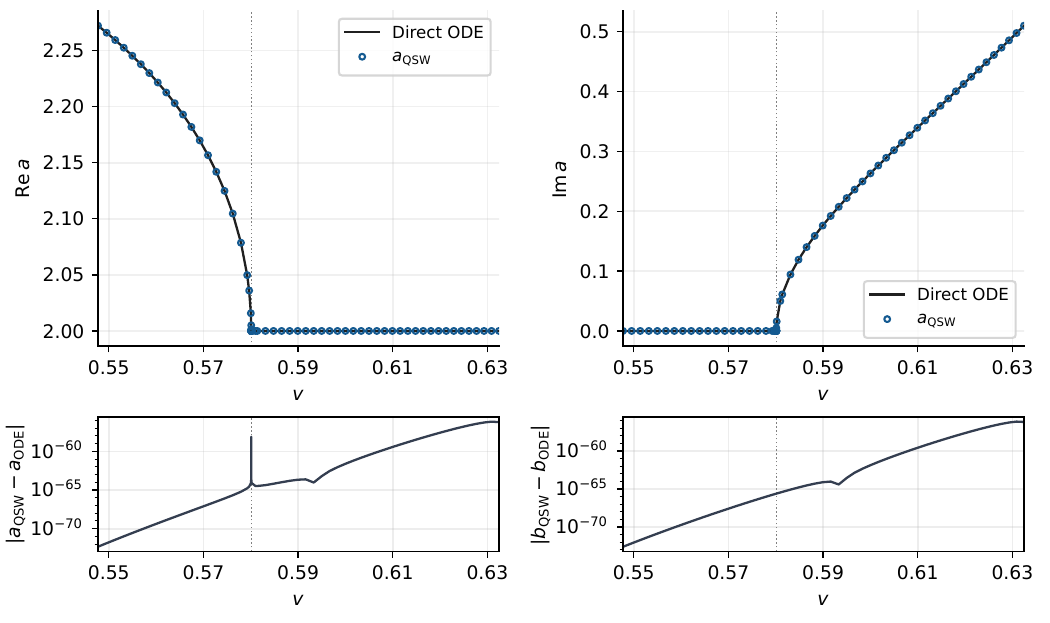}
\caption{Top panel: plots of the real and imaginary part of the Seiberg-Witten period $a$ computed with two different methods. The bottom panel gives the difference between the two methods.}
\label{fig:immagine1}
\end{figure}

 The results read
\begin{align}
t_{\rm in}
&=-\frac{\mathrm{W}_y[H_{\rm in},R_-]}
         {\mathrm W_y[H_{\rm in},R_+]}, \qquad t_{\rm up} =-\frac{B_{+-}}{B_{--}}, \quad \Theta=1-t_{\rm in} t_{\rm up}=1-e^{2\pi i a_D}
\label{tform1}\\
C_{\rm in}
&=
\frac{
(2i\varepsilon)^{i\varepsilon}e^{-i\omega r_-} }{
B_{--} \Theta }, \qquad
C_{\rm up}=
\frac{
e^{ikr_+}\delta^{2ikM}\,x^{2s+1}B_{--}
}{ \Theta \mathrm W_y[H_{\rm in},R_+]
}, \nn\\
\mathrm W_y[f,g] &= \Delta^{s+1} \left(fg'-f'g\right)\qquad k=\omega-\frac{mq}{2r+} \label{tform}
\end{align}
with
\begin{align}
    B_{\alpha \alpha'} &= e^{\frac{i\pi(1-\alpha')}{2}(\frac{1}{2}-m_3-a\alpha)} \frac{\Gamma(1-2\alpha a)}{\Gamma(\frac{1}{2}-\alpha a - \alpha' m_3)}
    \end{align}
the hypergeometric connection coefficients. In (\ref{tform1}) we introduce the dual Seiberg-Witten period $a_D$ computed from $t_{\rm in}$.
  On the other hand, the SW period $a$ appearing ubiquously in many of the formulas in this section is obtained by solving (\ref{compcond}).  In Figure \ref{fig:immagine1} we plot its real and imaginary part together with a numerical integration of the monodromy following \cite{Poghosyan:2020zzg}. We notice that at a certain value of $v$, $a$ develops an imaginary part and the real part becomes constant and equal to $2$ for $\ell =2$ \footnote{This fact was already know in literature for the Schwarzschild case. See the review \cite{Sasaki:2003xr}.}. At this point, the PM ansatz introduced in \cite{Cipriani:2026xmx} breaks down. In particular, $P_0$, $\hat{P}_0$ in that ansatz, develop poles for $a=2$.

  \begin{figure}
	\centering
	\includegraphics[width=1\textwidth]{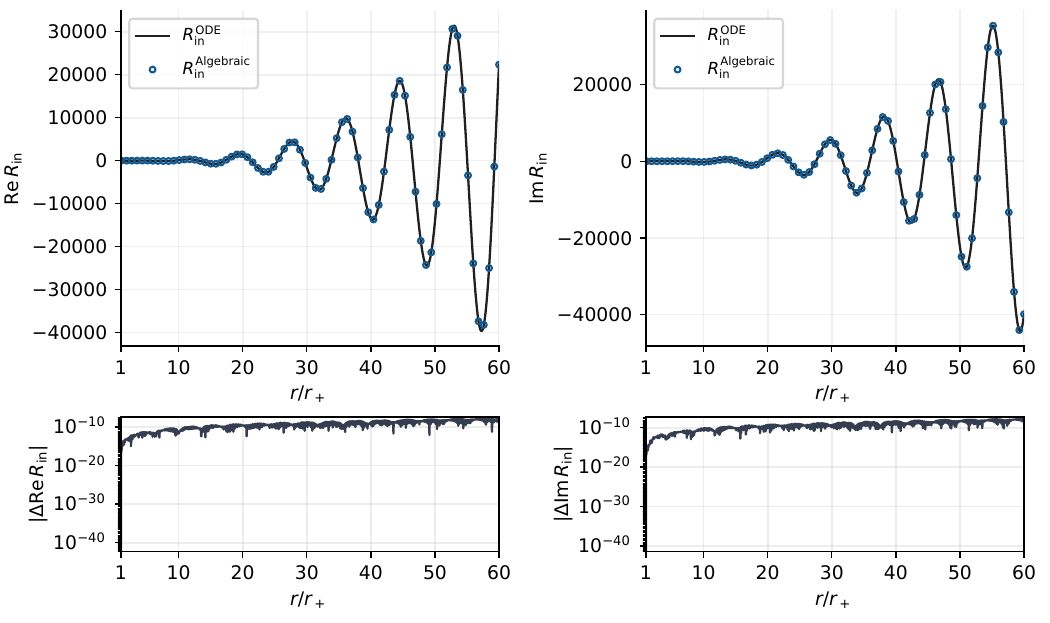}
	\caption{Top panel: plots of the real and imaginary part of $\mathfrak R_{\rm in}$ in \eqref{rin}  computed with two different methods. The bottom panel gives the difference between the two methods.}
	\label{fig:immagine2}
\end{figure}

\begin{figure}
	\centering
	\includegraphics[width=1\textwidth]{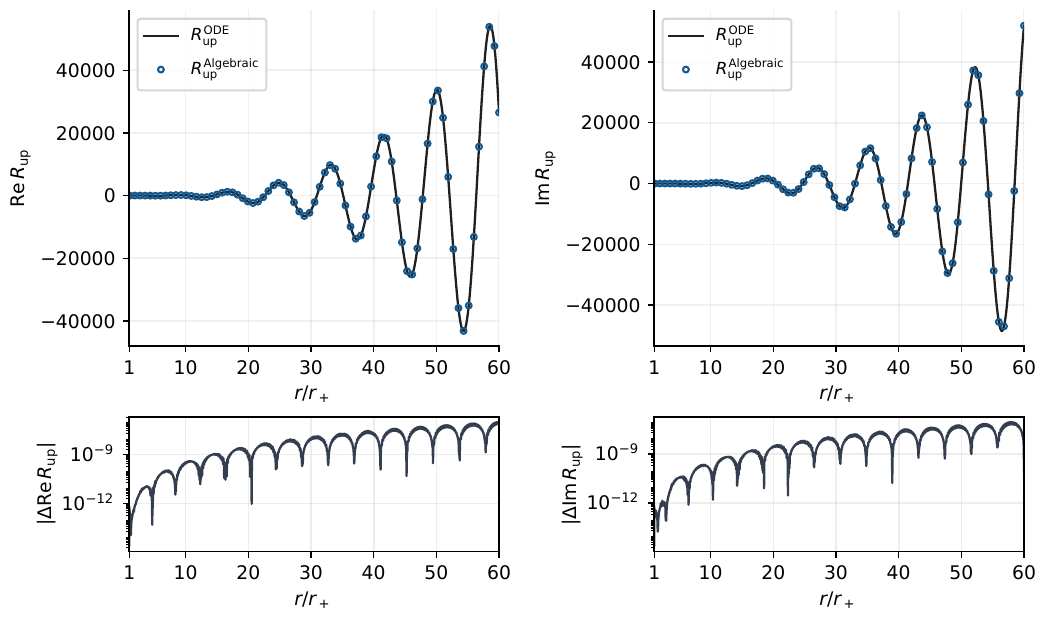}
	\caption{Top panel: plots of the real and imaginary part of $\mathfrak R_{\rm up}$ in \eqref{rin}  computed with two different methods. The bottom panel gives the difference between the two methods.}
	\label{fig:immagine3}
\end{figure}

In Figures \ref{fig:immagine2}-\ref{fig:immagine3} we display the results for $\ell=m=2$, $s=-2$, for $\mathfrak{R}_{\rm in,up}$ and the comparison against numerical results. The precision is controlled by three integers $N_{\rm top}$ (error in $P$, $\hat{P}$),
$N_{\rm tail}$ (error in $a$ ), $N_{\rm in}$ (error in $a_D$).

\section{The waveform and energy flux}

\begin{figure}[htbp]
\centering
\includegraphics[width=0.8\linewidth]{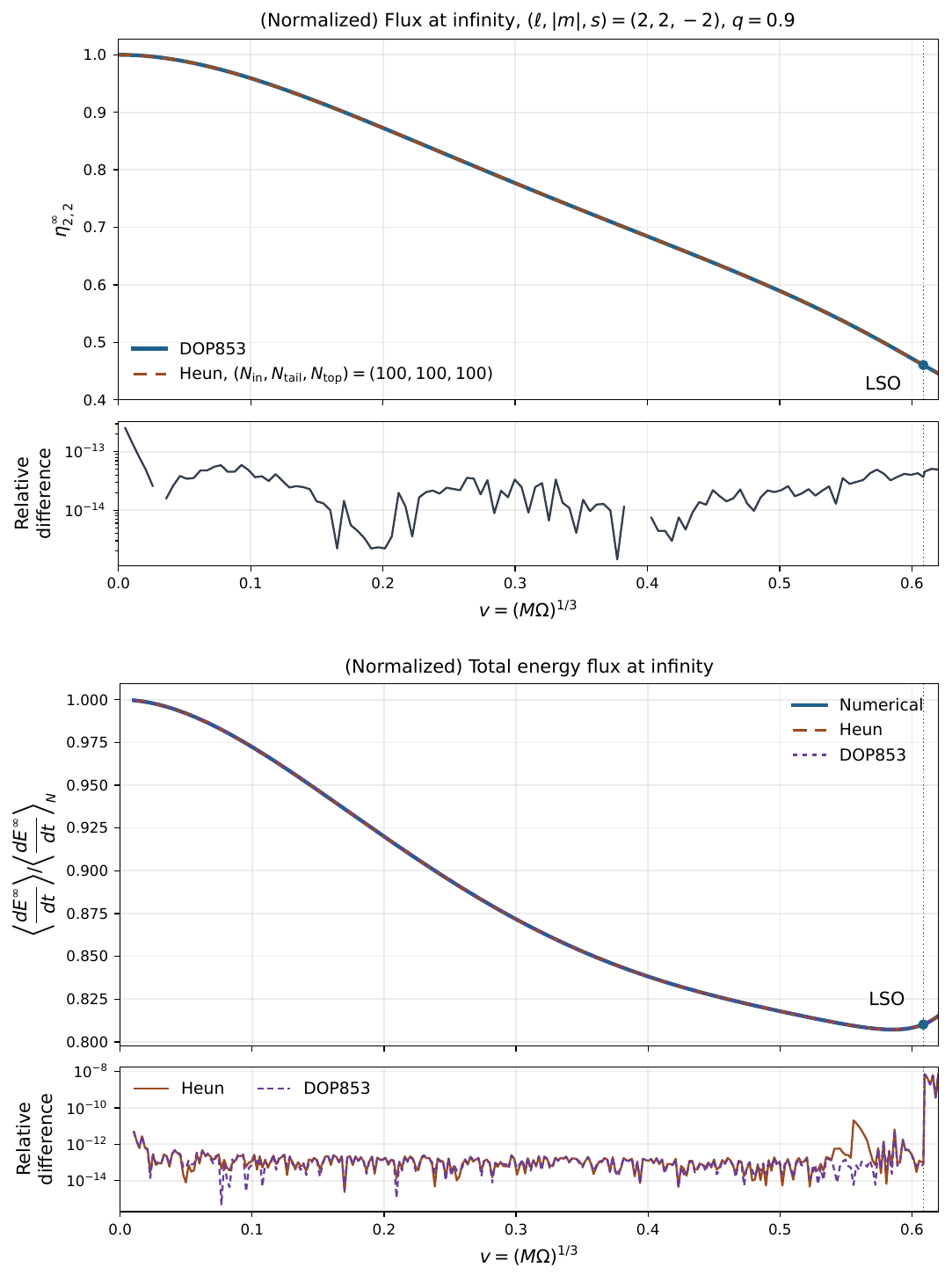}
\caption{Top panel: energy flux for the $\ell=2, m=2$ mode at $q=0.9$. There are some missing data in the relative difference. For those value of $v$ the error is less than the significative number of digits used for the computation and cannot be plotted on a logarithmic scale. Bottom panel: normalized total energy flux at infinity for $q=0.9$ computed with the Heun method and the DOP integrator and compared against the numerical data from \cite{Hughes:2001jr}. }
\label{figure3}
\end{figure}

Here we compute the gravitational waveform produced by a point-like source moving along a circular orbit of radius $r_0$, with angular velocity $\Omega$, and on the equator $\theta=\ft{\pi}{2}$.
We write
\begin{align}
v&=(M\Omega)^{1/3},
&
\frac{r_0}{M}
&=\frac{(1-qv^3)^{2/3}}{v^2},
&
\omega M
&= m v^3
\end{align}
The gravitational waveform at infinity is directly related to $\mathfrak{R}_{\rm in}$ via
\begin{align}
Z_{\ell m}^{\infty}
&=
\left[
A_0\mathfrak R_{\rm in}
+A_1\partial_r\mathfrak R_{\rm in}
+A_2\partial_r^2\mathfrak R_{\rm in}
\right]_{r=r_0}.
\end{align}
with $A_i$ given in \cite{Mino:1997bx}.
%
The time-averaged energy flux at infinity is
\begin{equation} \label{eq:energy_flux}
\left\langle\frac{dE^\infty}{dt}\right\rangle
=
\sum_{\ell=2}^{\infty}
\sum_{m=1}^\ell
\frac{|Z_{\ell m}^{\infty}|^2}{2\pi\omega^2}=\left\langle\frac{dE^\infty}{dt}\right\rangle_N \sum_{\ell=2}^{\infty}
\sum_{m=1}^\ell \eta_{\ell m}.
\end{equation}
with
\be
\left\langle\frac{dE^\infty}{dt}\right\rangle_N=\frac{32\mu^2 v^{10} }{5M^2}
\ee
$v$ is bound from above from its value at the last stable circular orbit (LSO), also called the innermost stable circular orbit (ISCO)\footnote{The radius of the LSO is determined by solving
\begin{equation}
1-\frac{6M}{r_{\rm LSO}}
+8q\left(\frac{M}{r_{\rm LSO}}\right)^{3/2}
-3q^2\left(\frac{M}{r_{\rm LSO}}\right)^2=0.
\end{equation}
}
\begin{align}
v_{\rm LSO}=\left[ \left( \ft{r_{\rm LSO}}{M}\right)^{3/2}+q\right]^{-1/3}.
\end{align}
For example
\begin{align}
 q &=0 ,  \qquad\qquad\quad   \ft{r_{\rm LSO}}{M}=6, \qquad \qquad  \qquad
v_{\rm LSO}=\frac{1}{\sqrt6}, \nn\\
 q &=0.9 ,  \qquad\qquad   \frac{r_{\rm LSO}}{M}\approx 2.32, \qquad\qquad
v_{\rm LSO}  \approx 0.61
\end{align}

 In Figure \ref{figure3} we plot the flux at infinity for the mode $\ell= m=2$, $s=-2$, $q=0.9$. For each $v$, we compute using the Heun recurrences, the separation constant $A$, the quantum SW period $a$, the solution $\mathfrak{R}_{\rm in}$ and its contribution to the energy flux. The computation is done for 121 equally spaced points in the interval  $v\in  [0,0.62]$,  using a script written in Python, and setting $N=N_{top}=N_{in}=100$ in \eqref{tail}, \eqref{poly} and \eqref{nin}, taking around a minute in an Apple Mac notebook.
The comparison is carried out with an eighth-order Runge–Kutta method for numerically solving ordinary differential equations  \cite[Chap.~II]{HairerNorsettWanner1993}. In the plot the numerical solution is dubbed DOP853, where the $8$ refers to the order of the Runge–Kutta and 5 and 3 are the orders of auxiliary formulas used to estimate the local error and adjust the step size.
 The total energy flux plot  sums over  the modes up to $\ell = 8$.  We compare the Heun results (300 points), with numerical simulations based on the integrator DOP853, and with the numerical ones obtained in \cite{Hughes:1999bq,Hughes:2001jr} by employing spectral techniques. As we can see, the agreement is of the order of $10^{-13}-10^{-12}$ (except in a small region where it arrives at $10^{-11}$) up to the LSO and then it jumps to $10^{-9}$ after it. The reason is that the employed data of \cite{Hughes:1999bq,Hughes:2001jr} are divided into two sets: the first set are data from $v=0$ to  $v_{LSO}$. The second set is for $v> v_{LSO}$. The number of points in the former set is 10000, while in the latter is 100. Consequently, the interpolation that has been used in order to evaluate the numerical curve on the points of the Heun and DOP procedures produces a larger error for the second set, corresponding to the zone beyond the LSO. By the way, the agreement is very good also beyond the LSO.

\subsection*{Conclusions}
In this Letter we have illustrated how to extend the work in \cite{Cipriani:2025ikx} and \cite{Cipriani:2026xmx} to the case of a Kerr geometry to compute the flux of gravitational waves. In a much longer paper we will detail our calculations and clarify many aspects of our theoretical construction: the connection with the MST procedure and with supersymmetric gauge theories, how to numerically compute the Seiberg Witten period and its dual which are crucial ingredients in our construction. When we were writing this paper we became aware of \cite{Parra-Martinez:2026gwu} in which the authors, building on \cite{Cipriani:2026xmx} and \cite{Ivanov:2025ozg}, obtain precision results resumming the PN series.  We think it is very satisfactory and important that algebraic computations can achieve the same level of precision of numerical solutions. These results pave the way for many future developments for self force calculations, Effective One Body approach and comparisons with the results coming from amplitudes. Furthermore, it would be interesting to use this method also for starting to explore the ultrarelativistic limit of gravitational fluxes in dynamical processes, according also to the recent results of \cite{Trestini:2026wxp}

\section*{Acknowledgements}
We thank S.Hughes for having shared with us his numerical data. F.F and J.F.Morales thank G.Bonelli, G.Di Russo and M.Bianchi for discussions. A.C. thanks S. Albanesi and R. Gamba for useful discussions and the INFN Section of Rome Tor Vergata for the kind hospitality during the intermediate stages of the project. \\
A.C. acknowledges support from the Deutsche Forschungsgemeinschaft (DFG) project “GROOVHY” (BE 6301/5-1 Projektnummer: 523180871).\\
Assistance on some computations in this paper was provided by the ChatGPT AI.

\newpage
\providecommand{\href}[2]{#2}\begingroup\raggedright\endgroup

\end{document}